\documentclass[12pt]{iopjournal}
\usepackage{etoolbox}

\usepackage[english]{babel}

\usepackage{float}

\usepackage{amsmath}
\usepackage{amsthm}
\usepackage{amssymb}
\usepackage{braket}
\usepackage{bbm}
\usepackage{graphicx}
\usepackage[numbers,sort&compress]{natbib}
\newcommand{\doi}[1]{doi:~\href{https://doi.org/#1}{\urlstyle{rm}\nolinkurl{#1}}}
\usepackage[nameinlink,noabbrev]{cleveref}
\crefrangelabelformat{equation}{(#3#1#4--#5#2#6)}

\usepackage{algorithm}
\usepackage{algpseudocode}

\AfterEndEnvironment{definition}{\noindent\ignorespaces}
\newtheorem{theorem}{Theorem}

\newtheorem{corollary}{Corollary}[theorem]

\newtheorem*{definition*}{Definition}
\AfterEndEnvironment{definition*}{\noindent\ignorespaces}
\newtheorem*{theorem*}{Theorem}

\newtheoremstyle{named}{}{}{\itshape}{}{\bfseries}{}{.5em}{\thmnote{#3}#1}
\theoremstyle{named}

\AfterEndEnvironment{eqnhighlight}{\noindent\ignorespaces}

\newcommand{\R}{\mathbb{R}}
\newcommand\norm[1]{\left|\left|#1\right|\right|}
\newcommand\rnorm[1]{\|#1\|}
\newcommand{\diag}{\textrm{diag}}
\newcommand{\ketbra}[2]{\ket{#1}\bra{#2}}
\newcommand{\I}{I}
\newcommand{\bigO}{\mathcal{O}}

\begin{document}

\title{Quantum circulant operators: a novel tool for sound source localization}

\author{Tal Gurfinkel$^{*}$, Yusen Wu, Jie Pan and Jingbo B Wang$^{*}$}

\affil{Centre for Quantum Information, Simulation and Algorithms, School of Physics, Mathematics and Computing, The University of Western Australia, Perth, Australia}

\affil{$^*$Authors to whom any correspondence should be addressed.}

\email{tal.gurfinkel@uwa.edu.au, yusen.wu@uwa.edu.au, jie.pan@uwa.edu.au, jingbo.wang@uwa.edu.au}


\begin{abstract}
We present a novel quantum algorithm for Sound Source Localization (SSL) built on the framework of Quantum Circulant Operators (QCOs). This approach integrates QCOs with Quantum Singular Value Transformation (QSVT)-based regression, forming a powerful computational primitive for detection and pattern-matching tasks. By exploiting the structure of circulant operators, our method provides a significant quantum advantage over classical algorithms for estimating the Time Difference of Arrival (TDOA), the key component in multilateration-based SSL. 
Specifically, the complexity of computing the TDOA between two signals of length $N$ is reduced to $\bigO(\log N)$, improving upon the classical complexity of $\bigO(N\log N)$. This performance gain is especially impactful when dealing with large number of signal pairs and long sample lengths frequently encountered in practical applications. The algorithm is validated through numerical simulations and tested on real-world acoustic datasets, delivering a high-performance quantum solution to a key signal processing problem, which has broad applications, including environmental monitoring, audio surveillance, and industrial safety.

\end{abstract}

\section{Introduction}

Localization of signal sources is typically realized through two primary approaches. The first relies on sensor arrays with predetermined spatial configurations (e.g., a uniform linear array). This method exploits the temporal and spatial characteristics of the source field, scanning the region of interest with synthesized beams and identifying source locations by detecting the regions that yield the maximum beamforming output energy. The second approach employs sparsely distributed sensors and estimates either the time difference of arrival (TDOA) or the received signal strength (RSS) of source signals between sensor pairs. These measurements, inferred from the spatial relationships between sources and sensors, are subsequently used to determine source positions through the underlying geometric configuration and signal propagation models. Extensive research has been dedicated to enhancing the speed and accuracy of both approaches. A central challenge, however, lies in the reliable estimation of TDOA and RSS. Owing to its distinctive computational capabilities, quantum computing presents a promising avenue for achieving more effective estimation of these quantities.

To localize a sound source, the first and most critical step is to determine TDOA, which is noted as $\Delta \tau$. This value represents the exact difference in time it takes for a sound wave to travel from its origin to two distinct microphones. Consider two microphone signals, $x,y\in\R^N$, both originating from the same sound source. Our primary goal is to accurately and efficiently calculate $\Delta \tau$ between the microphones.
 
This time difference is a critical parameter. By determining $\Delta \tau$ between multiple pairs of microphones, trilateration technique (\cite{LI2020103309,ASAAD2022109041,s24010068}) can be used to pinpoint the location of the source in space. Each calculated $\Delta \tau$ defines a location-dependent hyperbola on which the sound source must lie. The intersection of these hyperbolas from different microphone pairs gives rise to the precise position of the sound source. The accuracy of the final localization is directly dependent on the precision of the initial $\Delta \tau$ calculation.

The key idea presented in this paper is to encode all time shifts of $x$ as a circulant matrix $X$, and compare the colunms of $X$ with $y$ by calculating the action of the Moore-Penrose pseudoinverse of $X$ on $y$. We can thereby get the TDOA between $x$ and $y$ through this calculation. For large system size $N$, computing the matrix inverse (or  Moore-Penrose pseudoinverse) has been shown to be BQP-complete~\cite{harrow2009quantum}. Consequently, under a widely believed assumption ${\rm BQP}\neq {\rm BPP}$, the Moore-Penrose pseudoinverse is classically intractable. It is therefore natural to expect that quantum computation could provide a powerful tool for determining the TDOA. Classical algorithms for computing the TDOA, such as GCC/GCC-PHAT (\cite{cmes.2022.021407,s24010068}) scale on the order of $N\log N$ with signal length $N$. Our proposed algorithm provides a quantum advantage over these algorithms, scaling on the order of $\log N$ in terms of the signal length. Furthermore, given the data matrix $X$ and label $y$, computing the Moore-Penrose pseudoinverse can be considered as solving a related linear regression model-a standard framework for probing data correlations. Quantum algorithms for linear regression have been widely investigated~\cite{schuld2016prediction, wang2017quantum, yu2019improved, zhao2019quantum, chakraborty2023quantum}. Given a target error threshold $\epsilon$ and the condition number to $X$, previous works generally produce quantum circuit depths that scale polynomially with $1/\epsilon$~\cite{schuld2016prediction, wang2017quantum, yu2019improved, zhao2019quantum} or with the condition number~\cite{chakraborty2023quantum}. Consequently, these algorithms may suffer from impractically long circuit depths in high-accuracy regimes or when the data matrix is ill conditioned. We present the first quantum algorithm for linear regression whose circuit depth scales as $\log(1/\epsilon)$ and does not depend on the condition number. These advanced features broaden the applicability of our quantum algorithm, providing a practical quantum advantage over classical approaches. Numerical simulation benchmarking demonstrates that the proposed quantum algorithm can efficiently locate the signal sources with high accuracy.

\section{Methods}
\subsection{Preliminary material}\label{sec:prelim}
To calculate $\Delta\tau$ for the two signals $x,y\in\R^N$, we will encode one signal as a circulant matrix. Let $X\in\R^{N\times N}$ be the circulant matrix given by shifting $x$ by one entry per column. If we let ${c(i,j) = i-j \mod N}$, then ${X_{ij} = x_{c(i,j)}}$. That is,
\begin{equation}
    X = \begin{bmatrix}
        x_0 & x_{N-1} & \cdots & x_{1} \\
        x_1 & x_0 & \cdots & x_2 \\
        \vdots & \vdots & \ddots & \vdots\\
        x_{N-1} & x_{N-2} & \cdots & x_0
    \end{bmatrix}.
\end{equation}
The idea here is that each column of the matrix $X$ represents the signal $x$ shifted in the time domain by one time-step. This time-domain shift is equivalent to shifting the receiving microphone for the signal $x$ in the spatial domain, up to a change in amplitude. Thus, $\Delta\tau$ can be estimated by correlating the columns of $X$ with the second signal $y$. We may do so by solving the following linear regression minimization problem,
\begin{equation}\label{eq:regression_problem}
   \min_{w\in\R^N} \norm{Xw - y}_2^2.
\end{equation}
To understand why \cref{eq:regression_problem} will help recover $\Delta\tau$, suppose first that $\Delta \tau$ is a multiple of sample interval $\Delta t = T/N$, where $T$ is the sample duration. Then $y$ is exactly proportional to some column of $X$. Hence we know that there are some constants $\lambda \in\R$ and $1\leq j_*\leq N$ such that $y_i = \lambda X_{ij_*}$. The solution to \cref{eq:regression_problem}, therefore, has the form $w_i = \lambda \delta_{ij_*}$ (where $\delta_{ij}$ denotes the Kronecker delta). Written as a row vector, the shifting probability $w^T$ is given by
\begin{equation}\label{eq:simple_w_form}
    w^T = [0,\dots,0,\lambda,0,\dots,0],
\end{equation}
where $\lambda$ is in the $j_*$-th component. Let $\widetilde w := \frac{w}{\norm{w}_2}$, be the unit vector in the direction of $w$.
Then we can find the probability that $\Delta \tau = j_*\Delta t$ by evaluating
\begin{equation}
    P[\Delta\tau = j_*\Delta t] =\widetilde w_{j_*}.
\end{equation}
In general, if $\Delta \tau$ is not a multiple of $\Delta t$, then $w$ will not have the form of \cref{eq:simple_w_form}. However we could still evaluate the probability as a function of $\Delta\tau = j\Delta t$ and determine the optimal $\Delta\tau$ at the maximum probability. Thus, we will not assume that $\Delta \tau$ is a multiple of $\Delta t$ from now on.

It is well known \cite{penrose_pseudoinverse} that \cref{eq:regression_problem} has a solution given by the product of the Moore-Penrose pseudoinverse of $X$, denoted by $X^+$, and $y$. Giving us $w = X^+y$. The pseudoinverse $X^+$ can be calculated by reduced singular value decomposition (SVD) and expressing $X = U\Sigma V^\dagger$. If $\Sigma$ is non-singular, the reduced SVD leads to:
\begin{equation}\label{eq:pseudoinverse_svd}
    X^+ = V\Sigma^{-1} U^\dagger.
\end{equation}

If $\Sigma$ is singular, but $X^\dagger X$ is non-singular, then $X^+$ can be calculated by following least-mean-square (LMS) approach
\begin{equation}\label{eq:pseudoinverse_direct}
    X^+ = (X^\dagger X)^{-1} X^\dagger.
\end{equation}
In this case $X^\dagger$ is the transpose of $X$, since $X$ only has real entries. Note that $X$ may have rank less than $N$. In practice, solving \cref{eq:regression_problem} can be numerically unstable, and potentially difficult due to $X$ having a high condition number. Furthermore, if there is noise present in the environment, the solution to \cref{eq:regression_problem} will be unlikely to give a good approximation of the time difference $\Delta\tau$.

To mitigate a high condition number, help stabilize the calculation numerically, and suppress the effects of noise, a regularization term is introduced to \cref{eq:regression_problem}  (cf. \cite{ridge_regression}), resulting following optimization problem:
    \begin{equation}\label{eq:regression_problem_regularised}
         \min_{w\in\R^N} \norm{Xw - y}^2_2 + \alpha\norm{w}^2_2.
    \end{equation}
Note that \cref{eq:regression_problem_regularised} written in the form above is a form of Tikhonov regularization. We can also view this problem from the Lagrange multiplier perspective, by recasting it as a constrained minimization problem, whereby the constant $\alpha$ would be the Lagrange multiplier. The solution to \cref{eq:regression_problem_regularised} is given in the form
\begin{equation}\label{eq:regularised_solution}
    w = (X^\dagger X + \alpha \I)^{-1} X^\dagger y.
\end{equation}
Similar to \cref{eq:pseudoinverse_svd},  $w$ can be solved in terms of the non-reduced SVD of $X = U\Sigma V^\dagger$ \cite{regularization_of_inverse_problems} as follows. Let $\Sigma^+$ be the diagonal matrix such that
\begin{equation}
    (\Sigma^+)_{ii} = \frac{\Sigma_{ii}}{(\Sigma_{ii})^2+\alpha}.
\end{equation}
Then $w$ can be written, analogously to \cref{eq:pseudoinverse_svd}, as
\begin{equation}\label{eq:reg_pseudo_svd}
    w = V\Sigma^+U^\dagger y.
\end{equation}
Having computed $w$ as above, we can calculate the shifting probability that $\Delta\tau = j\Delta t$ approximately,
\begin{equation}\label{eq:probability_delta_approx}
     P[\Delta\tau = j\Delta t] \approx \widetilde w_j.
\end{equation}
It turns out that this is a good approximation, which is robust under the presence of noise, provided an appropriate choice of regularization parameter $\alpha$. An analysis of this is given in \cref{sec:method_discussion}. We can now approximate $\Delta\tau$ by finding the expected value of the distribution given by $\widetilde w$, and scaling it by the sample interval $\Delta t$. That is,
\begin{equation}\label{eq:expected_delta_tau}
    \Delta\tau \approx \mathbb{E}[\widetilde w]\Delta t = \Delta t\sum_j j\widetilde w_j.
\end{equation}

\subsection{Quantum Algorithm}
As outlined in \cref{sec:prelim}, the main difficulty in recovering the TDOA between $x$ and $y$ is in calculating the solution $w$ to the optimization problem in \cref{eq:regression_problem_regularised}. By employing the quantum singular value transform (QSVT), a quantum advantage can be achieved \cite{QSVT/10.1145/3313276.3316366} in preparing the pseudoinverse $X^+$ efficiently. Since the QSVT acts as a polynomial on the singular values of a matrix, we can prepare $w$ as in \cref{eq:reg_pseudo_svd} by applying a polynomial approximation of the matrix function $f(x) = \frac{x}{x^2+\alpha}$ to $X^\dagger$. Since $X^\dagger$ will not be a unitary matrix generally, we shall block-encode it first.
\subsubsection{Block-Encoding of Circulant Matrices}\label{sec:block_encoding}
\begin{definition*}[Block-Encoding]
    Suppose that $A$ is an $n$-qubit matrix, $\alpha,\varepsilon\in\mathbb{R}_+$ and $m\in\mathbb{N}$, then we say that the $(n+m)$-qubit unitary $U_A$ is an $(\alpha,m,\varepsilon)$-block-encoding of $A$ if 
    \begin{equation}
        \|A-\alpha\left(\bra{0^m}\otimes \I\right)U_{A}(\ket{0^m}\otimes \I)\|\leq\varepsilon.
    \end{equation}
\end{definition*}
The matrix which we wish to block-encode, $X^\dagger$, is an $n:= \log(N)$ qubit matrix. Although $X^\dagger$ is not unitary, we can decompose it into a linear combination of unitaries $C^j$, given by powers of the matrix
\begin{equation}
    C = \begin{bmatrix}
        0 & 1 & \cdots & 0\\
        \vdots & 0 & \ddots & 0\\
        0 & \vdots & \ddots & 1\\
        1 & 0 & \cdots & 0
    \end{bmatrix}.
\end{equation}
The matrix $C^j$ can also be defined as the matrix whose entries are given by the following expression,
\begin{equation}
    (C^j)_{ik} = \begin{cases}
        1, & \textrm{if } k = i+j \mod N\\
        0, & \textrm{otherwise}.
    \end{cases}
\end{equation}
Now we can write $X^\dagger = \sum_{j=0}^{N-1}\textrm{sign}(x_{j})|x_{j}| C^j$. It should be noted that since $X$ is a matrix with only real entries, $X^\dagger$ is simply the transpose of $X$. Therefore, $X$ can also be block encoded in the same way, by replacing $C$ with its transpose. To block-encode $X^\dagger$ using the unitaries $C^j$, we will also need state-preparation unitaries which encode the signal $x$ itself. Various state-preparation methods have been proposed \cite{PhysRevA.104.062414}. We assume that there are unitaries $O_x$ and $\widetilde O_x$ such that 
\begin{equation}\label{eq:state_prep_error}
    \norm{O_x \ket{0^m} - \frac{1}{\sqrt{\norm{x}_1}}\sum_{j=0}^{N-1} \sqrt{|x_{j}|}\ \ket{j}}_2\leq \varepsilon_X,
\end{equation}
\begin{equation}\label{eq:state_prep_error_signed}
    \norm{\widetilde O_x \ket{0^m} - \frac{1}{\sqrt{\norm{x}_1}}\sum_{j=0}^{N-1} \textrm{sign}(x_{j})\sqrt{|x_{j}|}\ \ket{j}}_2\leq \varepsilon_X,
\end{equation}
where $m = \bigO(\log(N))$ and $\norm{x}_1 = \sum_{j=0}^{N-1}|x_j|$ denotes the 1-norm of $x$. Note that the difference between $O_x$ and $\widetilde O_x$ is that the latter encodes the sign of the signal amplitude while the former is oblivious to it. We will assume that both of the state preparation unitaries $O_x$ and $\widetilde O_x$ are efficiently implementable \cite{PhysRevA.104.062414,OBrien2025quantumstate,mcardle2025quantumstatepreparationcoherent, green2025quantumencodingstructureddata}. 

Let $\textrm{Control}_k(C^j)$ denote the controlled version of the unitary $C_j$, with a control on the $k$-th ancilla qubit. Explicitly,
\begin{equation}
    \textrm{Control}_k(C^j) = (\I_{k-1}\otimes\ketbra{0}{0}\otimes \I_{m-k})\otimes \I_n+ (\I_{k-1}\otimes\ketbra{1}{1}\otimes \I_{m-k})\otimes C^j
\end{equation}
If we let $\Omega = \prod_{j=0}^{n-1}\textrm{Control}_{(n-1)-j}(C^{2^{j}})$, then we can block-encode $X^\dagger$ as
\begin{equation}\label{eq:block_encoding_U_x_dagger}
    U_{X^\dagger} = (O_x^\dagger\otimes\I)\Omega(\widetilde O_x\otimes\I).
\end{equation}
\begin{figure}[h]
    \centering
    \raisebox{-96.74597pt}{\includegraphics{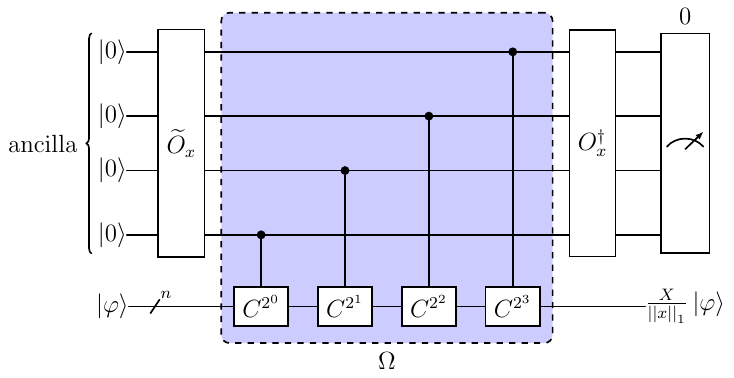}}
    \caption{Quantum circuit for $U_{X^\dagger}$, the block-encoding of $X^\dagger$ with $N = 16$.}
    \label{fig:block_encoding_circuit}
\end{figure}
\begin{theorem}\label{thm:block_encoding}
    The unitary $U_{X^\dagger}$ is a $(\norm{x}_1, m, 2\norm{x}_1\varepsilon_X)$-block-encoding of ${X^\dagger}$ (\cref{fig:block_encoding_circuit}). It can be implemented with $\bigO(n)$ one or two-qubit gates, and one call to each of $O_x$ and $\widetilde O_x$.
\end{theorem}
\begin{proof}
    First, consider the action of $\Omega$ on an arbitrary state in the form $\ket{j}\ket{\psi}$, where $j\in\{0,1\}^n$ and $\ket{\psi}$ is any state such that $\ket{j}\ket{\psi}$ is a pure state. We may write $\ket{j} = \ket{j_0j_1\cdots j_{n-1}}$ where $j_k\in\{0,1\}$. Let $K$ be the set of all $k\in\{0,\dots,n-1\}$ such that $j_k = 1$. Then
    \begin{equation}
        \Omega\ket{j}\ket{\psi} = \ket{j}\left(\prod_{k\in K}C^{2^{n-k-1}}\right)\ket{\psi}.
    \end{equation}
    Now since $\sum_{k\in K} 2^{n-k-1} = j$, it follows that $\prod_{k\in K}C^{2^{n-k-1}} = C^j$. Hence we see that the action of $\Omega$ is simply,
    \begin{equation}
        \Omega\ket{j}\ket{\psi} = \ket{j}(C^j\ket{\psi}).
    \end{equation}
    Now to show that $U_{X^\dagger}$ is indeed a block-encoding of $X^\dagger$, we first consider the simplest case. Namely, when there is no state-preparation error, i.e. $\varepsilon_X=0$. The following argument (\crefrange{eq:block_encoding_action_start}{eq:block_encoding_action_end}) has been slightly modified from \cite{Kothari2014Thesis,doi:10.1137/16M1087072}.
    Consider the action of $U_{X^\dagger}$ on $\ket{0^m}\ket{\psi}$ (where $\ket{\psi}$ is an arbitrary state),
    \begin{align}
        U_{X^\dagger}\ket{0^m}\ket{\psi} &= (O_x^\dagger\otimes\I)\Omega(\widetilde O_x\otimes\I)\ket{0^m}\ket{\psi}\label{eq:block_encoding_action_start}\\
        &= (O_x^\dagger\otimes\I)\Omega\left(\frac{1}{\sqrt{\norm{x}_1}}\sum_{j=0}^{N-1} \textrm{sign}(x_{j})\sqrt{|x_{j}|}\ \ket{j}\ket{\psi}\right)\\
        &= (O_x^\dagger\otimes\I)\left(\frac{1}{\sqrt{\norm{x}_1}}\sum_{j=0}^{N-1} \textrm{sign}(x_{j})\sqrt{|x_{j}|}\ \ket{j}C^j\ket{\psi}\right)\\
        &= \frac{1}{\norm{x}_1}\ket{0^m}\left(\sum_{j=0}^{N-1}x_{j}C^j\ket{\psi}\right) + \ket{\Psi^\perp}.\label{eq:block_encoding_action_end}
    \end{align}
    In the equation above $\ket{\Psi^\perp}$ is a state such that $(\ketbra{0^m}{0^m}\otimes\I)\ket{\Psi^\perp} = 0$.
    Thus we can conclude that $U_{X^\dagger}$ is a block-encoding of $X^\dagger$ as can be observed from the following equation,
    \begin{equation}
        \left(\bra{0^m}\otimes \I\right)U_{X^\dagger}(\ket{0^m}\otimes \I) = \frac{X^\dagger}{\norm{x}_1}.
    \end{equation}
    The case where $\varepsilon_X>0$ is considered in \cref{sec:block-encoding-error}.
\end{proof}

 Note that the operators $O_x\otimes\I$, $\widetilde O_x\otimes\I$ are effectively the PREP and UNPREP operators of the LCU algorithm \cite{doi:10.1137/16M1087072}. Furthermore, the structure of the circuit is reminiscent of the quantum phase estimation (QPE) circuit. Block-encodings of circulant matrices and, more generally, block-encodings of Toeplitz and Hankel matrices have been discussed in \cite{Mahasinghe_2016, doi:10.1098/rsos.160906, PhysRevA.104.062414}.

\subsubsection{Regularized Regression via QSVT}\label{sec:qsvt}
\begin{figure}[h]
    \centering
    \includegraphics{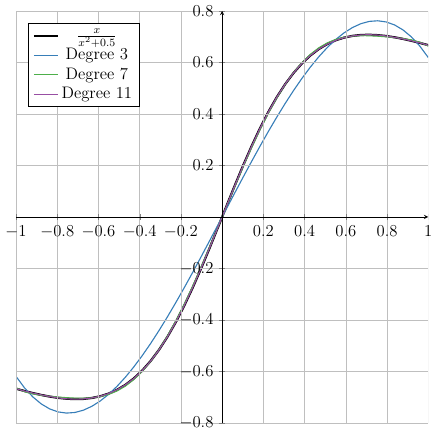}
    \includegraphics{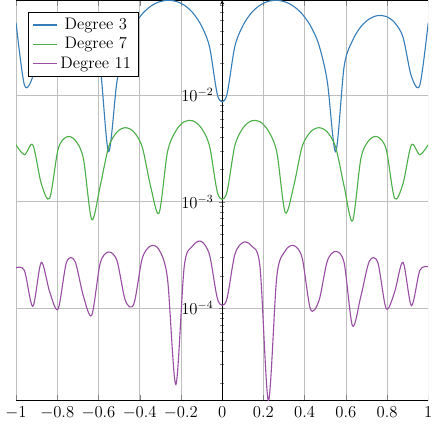}
    \caption{Polynomial approximations $P(x)$ of $f(x) = \frac{x}{x^2+\alpha}$ with $\alpha = 0.5$ (left) and the approximation error $|f(x)-P(x)|$ (right).}
    \label{fig:poly_approx}
\end{figure}

Recall that our goal is to calculate $\Delta\tau$ by computing $w = X^+y$. The role of the QSVT in our algorithm is to prepare $X^+$. We already have a block-encoding of $X^\dagger$ and which we will now seek to apply the function $f(x) = \frac{x}{x^2+\alpha}$ to the singular values of $X^\dagger$ via the QSVT. Since the QSVT is only capable of applying polynomial transformations to the singular values, we will first find a polynomial approximation of $f$.
\begin{theorem}[Polynomial Approximation to $\frac{x}{x^2+\alpha}$]\label{thm:poly_approx}
    Suppose $\alpha>1/4$, then the function ${f(x)=\frac{x}{x^2+\alpha}}$ admits an approximation $P(x)=\sum_{j=0}^d a_j T_j(x)$ 
    such that for all $x\in [-1,1]$ and $\varepsilon_P\in(0,1-\frac{1}{2\sqrt{\alpha}})$ we have,
\begin{equation}
    |P(x)|\leq 1\quad\textrm{ and }\quad|f(x)-P(x)|_{[-1,1]}\leq \varepsilon_P,
\end{equation}
with 
\begin{equation}
    a_{2j+1}=(-1)^j\frac{2(\sqrt{\alpha+1}-\sqrt{\alpha})^{2j+1}}{\sqrt{\alpha+1}},\quad a_{2j}=0
\end{equation} and
\begin{equation}
     d=\bigO\left(\frac{\log\left(\frac{1}{\varepsilon_P}\right)}{\log(\sqrt{\alpha+1}+\sqrt{\alpha})}\right).
\end{equation}
\end{theorem}
The proof to \cref{thm:poly_approx} is given in \cref{apx:poly_approx}. See \cref{fig:poly_approx} for a visualization of this approximation. We remark that the condition $\alpha > 1/4$ is required in order to satisfy $|P(x)|\leq 1$ without scaling the function $f(x)$. The function $f(x)$ has a maximum of $f(\sqrt{\alpha}) = \frac{1}{2\sqrt{\alpha}}$. Thus we can ensure that $|P(x)|\leq 1$ for all $x\in[-1,1]$ by scaling $f$ and $P$ by a factor of $2\sqrt{\alpha}(1-\varepsilon_P)$. Note that in practice, the required degree $d$ to achieve a good approximation has less desirable scaling in \cref{cor:scaled_poly_approx} when compared to \cref{thm:poly_approx}.
\begin{corollary}\label{cor:scaled_poly_approx}
    Suppose that $\alpha\in(0,1/4]$ and let $g:\R\to\R$ be the function given by
    \begin{equation}
        g(x) = 2\sqrt{\alpha}(1-\varepsilon_P)f(x) = \frac{2x(1-\varepsilon_P)\sqrt{\alpha}}{x^2+\alpha}.
    \end{equation}
    Then $g(x)$ admits an approximation $\tilde P(x)=2(1-\varepsilon_P)\sqrt{\alpha}\sum_{j=0}^d a_j T_j(x)$ such that for all $x\in [-1,1]$ we have $|\tilde P(x)|\leq 1$,
    \begin{equation}
        |g(x)-\tilde P(x)|_{[-1,1]}\leq \varepsilon_P,
    \end{equation}
    with $a_j$ as in \cref{thm:poly_approx} and 
    \begin{equation}
        d=\bigO\left(\frac{\log\left(\frac{1}{\varepsilon_P}\right)}{\log(\sqrt{\alpha+1}+\sqrt{\alpha})}\right).
    \end{equation}
\end{corollary}

\begin{figure}
    \centering
    \raisebox{-46.50793pt}{\includegraphics{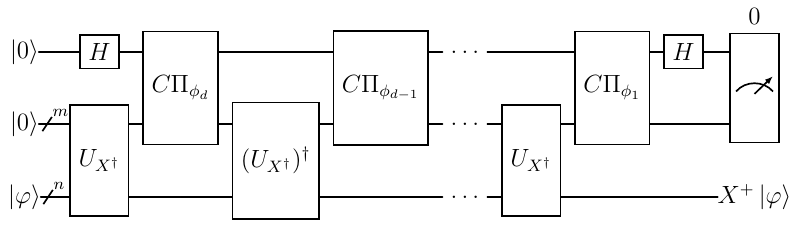}}
    \caption{Quantum circuit for computing $X^+$.}
    \label{fig:x_plus_circuit}
\end{figure}

We can now describe the quantum singular value transform, as given in \cite{QSVT/10.1145/3313276.3316366}. Since our polynomial approximation $P(x)$ (from \cref{thm:poly_approx}) is odd, we will only be concerned with the QSVT for odd polynomials. For even polynomials, the following definitions, along with \cref{thm:qsvt_real} all have slightly different forms.  
\begin{definition*}[Odd Polynomial Applied to Singular Values]
    Let $P$ be an odd polynomial and $A$ be any matrix. Let $A = U\Sigma V^\dagger$ be the SVD of $A$. By $P(\Sigma)$ we denote the diagonal matrix whose elements are $P(\Sigma)_{ii} = P(\Sigma_{ii})$. We now define the function
    \begin{equation}
        P^{(SV)}(A) = UP(\Sigma)V^\dagger.
    \end{equation}
\end{definition*}
\begin{definition*}[Odd Alternating Phase Modulation Sequence]
    Given a matrix $A$, suppose that there exists a unitary $U$ and projectors $\widetilde \Pi$ and $\Pi$ such that $A = \widetilde\Pi U \Pi$. For any odd degree $d\in\mathbb{Z}$ and any set of angles $\Phi\in\R^d$, we define the alternating phase modulation sequence $U_\Phi$ as follows,
     \begin{equation}
        U_\Phi = e^{i\phi_1(2\widetilde\Pi-\I)} U \prod_{j=1}^{\frac{d-1}{2}}\left(e^{i\phi_{2j}(2\Pi-\I)} U^\dagger e^{i\phi_{2j+1}(2\widetilde\Pi-\I)}U\right).
    \end{equation}
\end{definition*}
\begin{theorem}[QSVT for Odd Real Polynomials]\label{thm:qsvt_real}
    Given a matrix $A$ and an odd, degree-$d$ polynomial $P\in\mathbb{R}[x]$ such that $|P(x)|\leq 1$ for all $x\in [-1,1]$, suppose that there exists a unitary $U$ and projectors $\widetilde \Pi$ and $\Pi$ such that $A = \widetilde\Pi U \Pi$. Then there exists a $\Phi = (\phi_1,\dots,\phi_d)\in\R^d$ such that
    \begin{equation}
        P^{(SV)}(A) = (\bra{+}\otimes\widetilde\Pi) U^\Phi(\ket{+}\otimes\Pi),
    \end{equation}
     where
    \begin{equation}
        U^\Phi = \ketbra{0}{0}\otimes U_\Phi + \ketbra{1}{1}\otimes U_{-\Phi}.
    \end{equation}
\end{theorem}
We can now apply the QSVT theorem to create a quantum circuit which prepares a state that encodes $w = X^+y$. From this point forward, we will assume that the signals $x$ and $y$ have been normalized in the $\ell^1$ and $\ell^2$ norms respectively, i.e. $\norm{x}_1 = 1$ and $\norm{y}_2 = 1$. Thus we have an $n$-qubit matrix $X^\dagger$ along with projectors ${\widetilde\Pi = \Pi = \ketbra{0^m}{0^m}}\otimes \I_n$, and a block-encoding $U_{X^\dagger}$ which satisfies $\norm{X^\dagger-(\bra{0^m}\otimes \I_n) U_{X^\dagger}(\ket{0^m}\otimes \I_n)}\leq\varepsilon_X$. Therefore, by \cref{thm:qsvt_real}, using the polynomial approximation given in \cref{thm:poly_approx}, there exist angles $\Phi = (\phi_1,\dots,\phi_d)\in\R^d$ such that
\begin{equation}\label{eq:QSVT_approx_error}
\begin{split}
    \varepsilon_{QSVT}&=\norm{X^+ - (\bra{+}\otimes\widetilde\Pi) (U_{X^\dagger})^\Phi(\ket{+}\otimes\Pi)}\\
    &\leq\varepsilon_P + 2\sqrt{\varepsilon_X}\left(\frac{4\log\left(\frac{1}{\varepsilon_P}\right)}{\log(\sqrt{\alpha+1}+\sqrt{\alpha})} + 9\right).
\end{split}
\end{equation}
\begin{figure}
    \centering
    \raisebox{-58.35005pt}{\includegraphics{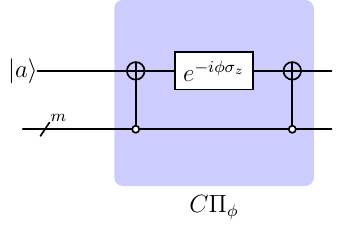}}
    \caption{Quantum circuit for $C\Pi_\phi = \ketbra{a}{a}\otimes e^{(-1)^ai\phi(2\Pi-\I)}$ (controlled $e^{i\phi(2\Pi-\I)}$).}
    \label{fig:cpi_circuit}
\end{figure}
A proof of \cref{eq:QSVT_approx_error} is given in \cref{sec:qsvt_approx_error}.
To implement the QSVT circuit we need to make use of a controlled $(U_{X^\dagger})_\Phi$ operator. We will do so by implementing a controlled $e^{i\phi(2\Pi-\I)}$ gate, which we shall denote as $C\Pi_\phi$, that acts as either $e^{i\phi(2\Pi-\I)}$ or $e^{-i\phi(2\Pi-\I)}$ (see \cref{fig:cpi_circuit}). This allows us to build our quantum circuit (\cref{fig:x_plus_circuit}) which prepares the state $X^+\ket{y}$. To state our result (\cref{thm:main}) , we will assume that there is an $m$-qubit state-preparation unitary $O_y$ for $y$ and some $\varepsilon_y>0$ such that,
\begin{equation}
    \norm{O_y\ket{0^m}-\sum_{j=0}^{N-1}y_j\ket{j}}_2\leq\varepsilon_y.
\end{equation}
The error for our circuit will then be at most
\begin{equation}\label{eq:QSVT_approx_error_with_y}
    \varepsilon_{w} \leq 
    \varepsilon_{QSVT}(1+\varepsilon_y) + \varepsilon_y,
\end{equation}
where $\varepsilon_{QSVT}$ is the error bounded above in \cref{eq:QSVT_approx_error}. Thus we can summarize our result as follows,
\begin{theorem}\label{thm:main}
    There is a quantum circuit (\cref{fig:x_plus_circuit}) that efficiently calculates $X^+\ket{y}$ (with error given by \cref{eq:QSVT_approx_error_with_y}) using $2m+2$ qubits, with circuit depth
    \begin{equation}
        \bigO\left(\frac{\log(\frac{1}{\varepsilon_P})}{\log(\sqrt{\alpha+1}+\sqrt{\alpha})}\right),
    \end{equation}
    gate complexity
    \begin{equation}
        \bigO\left(\frac{\log(N)\log(\frac{1}{\varepsilon_P})}{\log(\sqrt{\alpha+1}+\sqrt{\alpha})}\right),
    \end{equation}
    and $\bigO\left(\log(\frac{1}{\varepsilon_P})/\log(\sqrt{\alpha+1}+\sqrt{\alpha})\right)$ calls to $O_X$ and $\widetilde O_X$ respectively.
\end{theorem}

\newcommand{\algName}{algorithm} % Set the custom name here.
\newcommand{\customref}[2]{\hyperref[#1]{#2~\ref*{#1}}} % Use this to reference using a custom name, usage: \customref{figure label}{name}.
\newcommand{\algoref}[1]{\customref{#1}{\algName}} % Use this to reference an algorithm environment using custom name set above.
\makeatletter
  \renewcommand{\ALG@name}{\expandafter\MakeUppercase \algName} % Changes the displayed name to the custom name, capitalises the first letter.
\makeatother

Recall from \cref{sec:prelim}, that the TDOA can be well-approximated by the mean of the distribution in $\ket{w}$ which can be seen as a proxy for the peak of this distribution (cf. \cref{eq:expected_delta_tau}). Thus to find the time difference $\Delta \tau$ from $\ket{w} := X^+\ket{y}$ (which is prepared up to $\varepsilon_w$-error) we can introduce the observable $E = \sum_{j=0}^{N-1}j\ketbra{j}{j}$. Then $\Delta\tau/\Delta t$ is well-approximated by the expectation $\bra{w}E\ket{w}$ (the mean of the distribution encoded in $\ket{w}$). To measure this efficiently, up to $\varepsilon_\tau$ error, we can apply amplitude estimation by introducing $O(1/\varepsilon_\tau)$-depth circuit overhead and $\bigO(1)$ quantum measurements. Alternatively one can directly estimate the expected value of the distribution encoded in $\ket{w}$ by sampling sufficiently many times. 

The entire method is summarized in \algoref{alg:main} below.  If this method is implemented classically then it will have a computational complexity of order between $O(N^2)$ and $O(N^3)$. When the circuit depth of $O_X$ is at most ${\rm poly}\log(N)$~\cite{PhysRevA.104.062414,OBrien2025quantumstate,mcardle2025quantumstatepreparationcoherent, green2025quantumencodingstructureddata}, and the error parameters are set to $\varepsilon_P=\varepsilon_\tau=\varepsilon$, the proposed quantum algorithm
only requires $\mathcal{O}({\rm poly}\log(N)\log(1/\varepsilon)\varepsilon^{-1})$ running-time complexity, \emph{exhibiting an exponential speed-up over classical counterparts in terms of the data dimension $N$}. Compared with previous quantum algorithms for solving linear systems and regression tasks~\cite{chakraborty2023quantum}, our result does not depend on the condition number of the matrix $X$, providing greater robustness when handling practical datasets that may involve ill-conditioned matrices.

\begin{algorithm}[H]
    \caption{TDOA approximation for sound source localization.}\label{alg:main}
    \begin{algorithmic}[1]
        \State Measure two signals $x,y\in\R^N$ produced by the same sound source.
        \State {\bf Ensure: }$\norm{x}_1 = 1$ and $\norm{y}_2=1$.
        \State The block-encoding $U_{X^\dagger}$ of $X^\dagger$ is prepared by \cref{eq:block_encoding_U_x_dagger} (\cref{fig:block_encoding_circuit}).
        \State The circuit given in \cref{fig:x_plus_circuit} produces a state $\ket{w}$ that is $\varepsilon_w$-close to $X^+\ket{y}$.
        \State Sample $\ket{w}$ to get an approximation of the mean which gives the TDOA.
    \end{algorithmic}
\end{algorithm}

\section{Numerical Results}
\begin{figure}[h]
    \centering
    \includegraphics[width=0.8\textwidth]{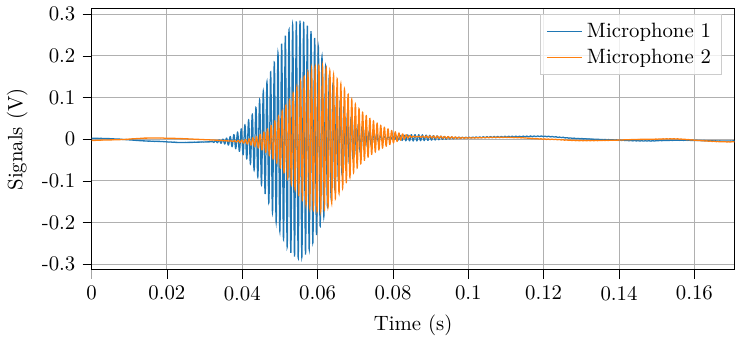}
    \caption{The signals measured by the pair of microphones 1 and 2 from the same sound source.}
    \label{fig:signal_pair_plot}
\end{figure}
To demonstrate the capabilities of our algorithm we simulated the circuit classically. We used real-world data, of a sound source recorded in an anechoic chamber by 3 microphones. An example of the recorded signals can be seen in \cref{fig:signal_pair_plot}. Microphone one and microphone two were placed 3.37m and 1.52m away from the sound source respectively. Thus the expected TDOA between the two recorded signals (assuming a speed of sound of 343m/s) is $0.0054$s. The sample frequency was $(\Delta t)^{-1} = 48000$ Hz, and $2^{13}$ samples were taken within a time period $T$ of $0.1707$s.
Thus the signals $x$ and $y$ (corresponding to the blue signal 1 and orange signal 2 respectively in \cref{fig:signal_pair_plot}), have signal length of $2^{13}$. Therefore we require $n=13$ qubits to encode the signals. In our simulations we could prepare the states $O_x\ket{0^m}$, $\widetilde O_x\ket{0^m}$ and $\ket{y} = \frac{1}{\norm{y}_2}\sum_{j=0}^{N-1}y_j\ket{j}$ without error (so $\varepsilon_X = \varepsilon_y = 0$). This means that the error due to the QSVT depends only on $\varepsilon_P$, the approximation error of the polynomial $P(x)$. In this case we used a regularization parameter value of $\alpha=0.3$ and approximation degree $d = 11$ to achieve an approximation error of $\varepsilon_P<0.002126$. Furthermore, since both $O_x$ and $\widetilde O_x$ are $13$-qubit operators, our proposed block-encoding would require $26$ qubits. To save on qubit cost we employed a different block-encoding scheme which is discussed in \cref{sec:fourier_block_encoding}. This allows to block-encode $X^\dagger$ using only $14$ qubits, at the cost of additional circuit depth and gate complexity. This method should be used for classical simulations only, since the scaling requirements of the number of qubits presents the bottleneck for classical simulations but not on quantum hardware.

\begin{figure}[h]
    \centering
    \includegraphics[width=0.8\textwidth]{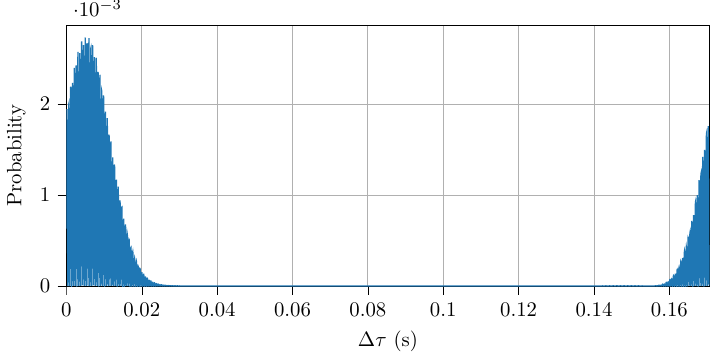}
    \caption{The state $X^+\ket{y}$, which encodes the probability distribution of the time difference}
    \label{fig:pair_qsvt_plot}
\end{figure}
The plot in \Cref{fig:pair_qsvt_plot} depicts the amplitude of $\ket{w}$, which corresponds to the probability distribution of $\Delta\tau$ . Since the signals were measured 0.0054 seconds apart, we expect a sharp peak at approximately $\Delta\tau = 0.0054$ (s), which can be observed in \cref{fig:pair_qsvt_plot}. We also remark that since we know that the TDOA is in the small regime (the distribution has a peak near $\Delta\tau=0$), we expect to see some sample values near the right hand side, in the $0.1600$s-$0.1707$s range. This can be observed in \cref{fig:pair_qsvt_plot}, and it occurs due to the intimate connection that our transformation has with the Fourier transform (see \cref{sec:method_discussion}) and the discrete Fourier transform's periodic nature. This wrap-around of the probability distribution will skew the estimated TDOA to be much larger than expected. We can overcome this by post-processing the sampled values of the distribution, and adjusting appropriately for the wrap-around.
The result from our simulation is $\Delta\tau \approx 0.0054$ (s), with an absolute error of $3.7\times 10^{-5}$ (s) and a percentage error of $0.68\%$.
\begin{figure}[hbt!]
    \centering
    \includegraphics{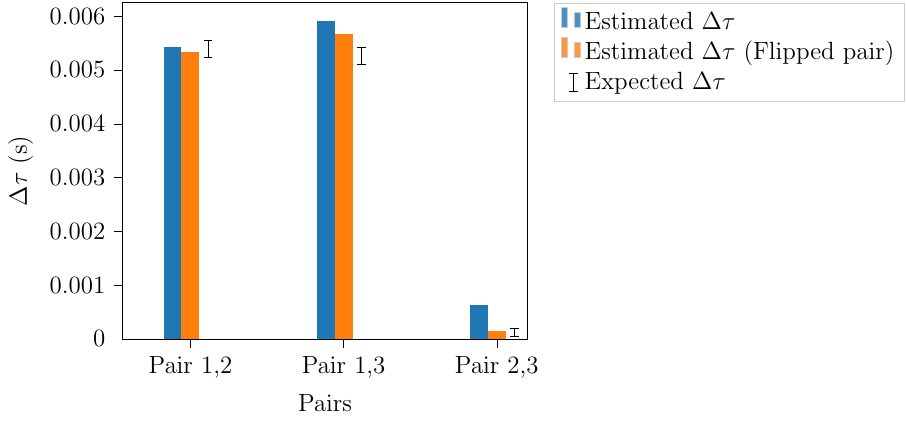}
    \caption{The estimated TDOA between each pair of microphones, compared to the expected TDOA range for the signal.}
    \label{fig:tdoa_comparison_1024}
\end{figure}
In \cref{fig:tdoa_comparison_1024} we compare the results of our TDOA estimation algorithm with the expected TDOA range for each pair of microphones. We compute the TDOA for each pair, as well as its flipped counterpart, to ensure that each signal is encoded in the circulant operator $X$. There are many factors which may affect the error rates in these results, such as the speed of sound, signal noise, and accuracy of the position of each microphone. The expected TDOA range was calculated taking into account a possible deviation $\pm 5\ \mathrm{ms}^{-1}$ in the speed of sound and the accuracy of 1 cm of the microphone positions. The error for the microphone pair (1, 3) is likely due to signal noise. We also remark that there is a difference when measuring the TDOA for a pair and its flipped counterpart. For example, there is a microphone pair (2, 3), as compared to measuring the TDOA for the flipped pair (3, 2). This occurs because of the difference in the shape of the two sound signals in each pair, which results in the probability distribution peaking at the same point but having slightly different sized tails. Hence, when we measure the mean of the distribution as an approximation of the TDOA we find two different results. 

\begin{figure}[H]
    \centering
    \includegraphics{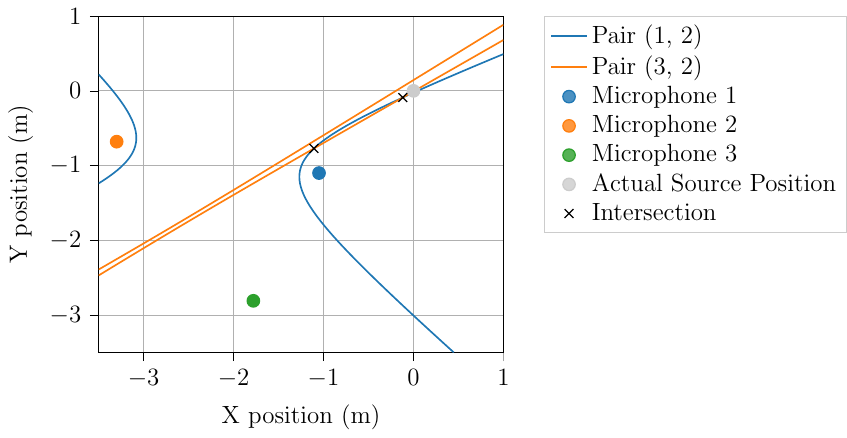}
    \caption{The hyperbolas given by \cref{eq:hyperbola} for the microphone pairs (1, 2) and (3, 2).}
    \label{fig:hyperbolas}
\end{figure}
To determine the location of the sound source one would now plot the hyperbolas given by
\begin{equation}\label{eq:hyperbola}
    \left|\sqrt{(x-p_i)^2 + (y-q_{i\vphantom{j}})^2} - \sqrt{(x-p_j)^2 + (y-q_j)^2}\right| = c_{\text{sound}}\Delta\tau,
\end{equation}
where $c_{\text{sound}}$ is the speed of sound and $p_i$ and $q_i$ are the $x$ and $y$ coordinates of the $i$-th microphone, respectively. As an example, we plot the hyperbolas (see \cref{fig:hyperbolas}) for the pairs which are within the appropriate error range. That is, the pairs (1, 2) and (3, 2). As can be seen, there are two intersections between the hyperbolas. An intersection is very close to the actual source position. In order to eliminate the other intersection, we would require additional microphones, as is the norm for TDOA trilateration. 

\section{Discussion on Methodology}\label{sec:method_discussion}
\subsection{Alternative block-encoding scheme}\label{sec:fourier_block_encoding}
In this section we describe an alternative block-encoding for $X^\dagger$, which requires significantly less qubits with a trade-off cost of additional circuit depth. The key idea is to exploit the structure of circulant matrices in the Fourier domain, and block-encode the matrix using the quantum Fourier transform (QFT). Let $F$ be the unitary matrix associated with the discrete Fourier transform (DFT), and let $\Lambda_x$ be the $n\times n$ diagonal matrix whose entries are the elements of\footnote{The scaling factor $\sqrt{N}$ appears since $F$ is the unitary DFT matrix, and the vector $\widehat x$ is the non-unitary DFT of $x$.} 
$\widehat x := \sqrt{N}Fx$. It is known (e.g. \cite{matrix_computations, QiangEtal2016}) that
\begin{equation}\label{eq:fourier_circulant_diagonal}
    X = F^\dagger\diag(\widehat x) F.
\end{equation}
Thus we also know that $X^\dagger = F^\dagger\diag(\widehat x^*)F$. We propose to block-encode the diagonal matrix $\diag(\widehat x^*)$ and apply the QFT in the appropriate way as an alternative block encoding for $X^\dagger$. Let $x_{\max} = \max_j |\widehat x^*_j|$. Then we can construct a $(x_{\max},1,0)$-block-encoding $U_{\widehat x^*}$ of $\diag(\widehat x^*)$ using the naive construction from proposition 12 of \cite{Takahira:2021xsr}. Note that since $\norm{x}_1 = 1$, we must have $x_{\max}\leq 1$, so we can actually modify the construction slightly to produce a $(1,1,0)$-block-encoding of $\diag(\widehat x^*)$. To do so, let $\cos\phi_j = |\widehat x^*_j|$ and $\varphi_j = \arg \widehat x^*_j$. Then $U_{\widehat x^*}$ will be given by
\begin{equation}
    U_{\widehat x^*} = \sum_{j=0}^{N-1} e^{i\varphi_j\sigma_z}e^{i\phi_j\sigma_y}\otimes\ketbra{j}{j}.
\end{equation}
The proposed block-encoding $U_{X^\dagger}$ is then given by $U_{X^\dagger} = F^\dagger U_{\widehat x^*} F$. We note that the gate complexity of this block-encoding is $\bigO(N)$, while only requiring one ancilla qubit. Compared to the block-encoding given in \cref{sec:block_encoding}, which has gate complexity $\bigO(\log N)$ and requires $\bigO(\log N)$ ancilla, the trade-off cost is clear. For classical simulations, additional ancilla cost presents a bottleneck. Hence we chose to simulate using the Fourier-based block-encoding. However, in the quantum regime one would always use the block-encoding given in \cref{sec:block_encoding} in order to achieve a quantum advantage over classical methods.

\subsection{Effectiveness of the method}
We wish to justify why \cref{eq:regression_problem_regularised} is effective at finding the time difference $\Delta\tau$ and robust in the presence of noise. The simplest way to do this is via an analysis in the frequency domain (\cref{sec:discrete_analysis}). However, doing this analysis for discrete signals still proves challenging. We do the same analysis in the analogous continuous case (\cref{sec:cts_analysis}) to showcase the effectiveness of the method.

\subsubsection{Discrete Analysis}\label{sec:discrete_analysis}
We shall begin with an analysis of the simplest case and then build upon it. Consider the solution to the non-regularized optimization problem \cref{eq:regression_problem} in \cref{sec:prelim}, given by the Moore-Penrose psuedoinverse $X^+ = (X^\dagger X)^{-1}X^\dagger$ (\cref{eq:pseudoinverse_direct}). We will do our analysis in the frequency domain via the DFT. Recall from \cref{sec:fourier_block_encoding} that $F$ denotes the unitary matrix associated with the DFT and that we denote $\widehat x := \sqrt{N}Fx$. Suppose that $\widehat x$ only has nonzero entries. Then the psuedoinverse for the non-regularized optimization problem can be written in a simple form in the frequency domain via the DFT. Recall \cref{eq:fourier_circulant_diagonal}:
\[
    X = F^\dagger\diag(\widehat x) F.
\]
We can use this to simplify \cref{eq:pseudoinverse_direct} as follows,
\begin{align}
    X^+ &= ((F^\dagger\diag(\widehat x)^\dagger F)(F^\dagger\diag(\widehat x) F))^{-1} (F^\dagger\diag(\widehat x)^\dagger F)\\
    &= F^\dagger(\diag(\widehat x)^\dagger\diag(\widehat x))^{-1} F (F^\dagger\diag(\widehat x)^\dagger F)\\
    &= F^\dagger\diag(\widehat x)^{-1}(\diag(\widehat x)^\dagger)^{-1}\diag(\widehat x)^\dagger F)\\
    &= F^\dagger \diag(\widehat x)^{-1}F
\end{align}
Recalling that $w = X^+ y$, we can apply the DFT to $w$ to get
\begin{equation}
    F w = \diag(\widehat x)^{-1} F y.
\end{equation}
Let $\widehat y :=\sqrt{N} F y$, be the DFT of $y$. Then we can calculate $w$ by taking the inverse DFT of the following vector
\begin{equation}\label{eq:w_in_fourier_simple}
    \widehat w^T = \left[\frac{\widehat y_0}{\widehat x_0},\dots,\frac{\widehat y_{N-1}}{\widehat x_{N-1}}\right].
\end{equation}
Suppose that $y$ is precisely some column of the matrix $X$, up to scaling. Then for some $k\in\mathbb{Z}_{N}$ and $\alpha\in\R$ we have $y_j = \alpha x_{j-k\text{ mod }N}$. Now taking the DFT of $y$, we have $\widehat y_j = \alpha\widehat x_j e^{-\frac{i2\pi}{N}jk}$. So $\widehat w_j = \alpha e^{-\frac{i2\pi}{N}jk}$. We can calculate $w$ explicitly using the inverse DFT,
\begin{equation}\label{eq:w_discrete_analysis_simple}
    w_l = \frac{1}{N}\sum_{j=0}^{N-1}\widehat w_j e^{\frac{i2\pi}{N}jl} 
    = \frac{\alpha }{N}\sum_{j=0}^{N-1}e^{-\frac{i2\pi}{N}j(k-l)} = \alpha\delta_{lk}.
\end{equation}
Thus we get \cref{eq:simple_w_form} exactly. We may now consider the solution to \cref{eq:regression_problem_regularised}, the regularized optimization problem in \cref{sec:prelim}. Recall that the solution to \cref{eq:regression_problem_regularised} is given by \cref{eq:regularised_solution}, which we restate for convenience:
\[
    w = X^+y = (X^\dagger X + \alpha \I)^{-1} X^\dagger y.
\]
Once again returning to the frequency domain, via the DFT, we can evaluate the pseudoinverse $X^+$ as follows:
\begin{align}
    X^+ &= F^\dagger(\diag(\widehat x)^\dagger\diag(\widehat x)+ \alpha \I)^{-1}  F (F^\dagger\diag(\widehat x)^\dagger F)\\
    &=F^\dagger(\diag(\widehat x)^\dagger\diag(\widehat x)+ \alpha \I)^{-1}\diag(\widehat x)^\dagger F
\end{align}
Consider the diagonal terms between $F^\dagger$ and $F$. We can simplify them into one diagonal matrix, whose entries are the entries of the following vector,
\begin{equation}
    \widetilde x^T = \left[\frac{\widehat x_0^*}{|\widehat x_0|^2+\alpha},\dots,\frac{\widehat x_{N-1}^*}{|\widehat x_{N-1}|^2+\alpha}\right].
\end{equation}
Thus we can write
\begin{equation}\label{eq:pseudoinverse_in_fourier}
    X^+ = F^\dagger\ \diag(\widetilde x)\ F.
\end{equation}
Hence $w$ can be written explicitly in terms of this diagonal matrix, as we did in \cref{eq:w_in_fourier_simple}. Since $w = X^+y$, then using \cref{eq:pseudoinverse_in_fourier} we get
\begin{equation}\label{eq:complicated_w_form}
    \widehat w^T = \left[\frac{\widehat {x}_0^* \widehat{y}_0}{|\widehat x_0|^2+\alpha},\dots,\frac{\widehat x_{N-1}^*\widehat{y}_{N-1}}{|\widehat x_{N-1}|^2+\alpha}\right].
\end{equation}
At this stage it is intractable to continue our analysis, especially if we allow for noise in each of the signals. Thus in the following \namecref{sec:cts_analysis}, we consider continuous signals as a model for our discrete signals. This allows us to continue our analysis and provide some intuition and formalism for the robustness of the method we propose, especially in the presence of noise. 

\subsubsection{Continuous Analysis}\label{sec:cts_analysis}
We shall continue our analysis from \cref{sec:discrete_analysis}, but considering continuous signals $m_i$ instead of the discrete signals $x$ and $y$. Our goal is to provide justification for the effectiveness of the method we propose, and in particular to the statements made at the end of \cref{sec:prelim}. In doing so, we will present an upper bound on $\alpha$, the regularization parameter of \cref{eq:regression_problem_regularised}, which will ensure that the solution to \cref{eq:regression_problem_regularised} will have an error of at most $\varepsilon_F>0$. First, we begin with the simplest case, following a similar strategy to \cref{sec:discrete_analysis}. Suppose that we have two signals $m_1,m_2:[0,T]\to\R$, such that for the source signal $S:[0,T]\to\R$ and $\beta_1,\beta_2,t_1,t_2\in\R$ we have
\begin{equation}\label{eq:cts_signals}
    m_j (t)= \beta_j S(t-t_j)\quad (\textrm{for }j = 1,2).
\end{equation}
Denote by $\widehat m_j$ and $\widehat S$ the Fourier transforms of $m_j$ and $S$ respectively. Then
\begin{equation}
    \widehat m_j(\omega) = \beta_j \widehat S(\omega)e^{-i\omega t_j}.
\end{equation}
Consider now \cref{eq:w_in_fourier_simple} with the continuous signals $m_i$ instead of the discrete signals $x$ and $y$.
\begin{equation}\label{eq:cts_w_fourier_simple}
   \widehat w := \frac{\widehat m_2(\omega)}{\widehat m_1(\omega)} = \frac{\beta_2}{\beta_1} e^{-i\omega(t_2-t_1)}.
\end{equation}
Let $w$ be the inverse Fourier transform of $\widehat w$. Then 
\begin{equation}\label{eq:cts_w_simple}
    w(t) =  \begin{cases}
        \beta& \textrm{if } t = t_2-t_1\\
        0& \textrm{otherwise}
    \end{cases},
\end{equation}
where $\beta = \frac{\beta_2}{\beta_1}$. As expected, \cref{eq:cts_w_simple} is precisely the continuous analog to \cref{eq:w_discrete_analysis_simple}, both of which give \cref{eq:simple_w_form} exactly.
Let us now consider a noise term $n_j$ for each $m_j$. We assume that the signal to noise ratio for each signal is sufficiently large so that $\beta_j|\widehat S(\omega)|\gg |\widehat n_j(\omega)|$.  With this in mind we modify \cref{eq:cts_signals} to include the noise,
\begin{equation}
    m_j = \beta_j S(t-t_j)+n_j(t)
\end{equation}
We shall now return to our analysis above, and do the analogous calculations with \cref{eq:complicated_w_form}.
\begin{equation}\label{eq:nearly_weiner_deconvolution}
    \widehat w := \frac{\widehat m_1^*(\omega)\widehat m_2(\omega)}{|\widehat m_1(\omega)|^2+\alpha}.
\end{equation}
The terms of $\widehat w$ are now more complicated than before. We shall consider the numerator, $\widehat m_1^*(\omega)\widehat m_2(\omega)$, first.
Since  $\beta_j|\widehat S(\omega)|\gg |\widehat n_j(\omega)|$, up to first order in $\widehat n_1$ and $\widehat n_2$ we have
\begin{equation}
    \widehat m_1^*(\omega)\widehat m_2(\omega) \approx \beta_1\beta_ |\widehat S(\omega)|^2e^{-i\omega(t_2-t_1)} + \beta_1\widehat S^*(\omega)\widehat n_2(\omega)e^{i\omega t_1} + \beta_2\widehat S(\omega)\widehat n_1^*(\omega)e^{-i\omega t_2}.
\end{equation}
For the denominator term of \cref{eq:nearly_weiner_deconvolution} we get
\begin{equation}
    |\widehat m_1(\omega)|^2+\alpha \approx \beta_1^2|\widehat S(\omega)|^2 + \beta_1(\widehat S^*(\omega)\widehat n_1(\omega)e^{i\omega t_1} + \widehat S(\omega)\widehat n_1^*(\omega)e^{-i\omega t_1}) + \alpha.
\end{equation}
Then returning to \cref{eq:nearly_weiner_deconvolution}  we have
\begin{equation}
    \widehat w = \frac{\beta_1\beta_2 |\widehat S(\omega)|^2 + \beta_1\widehat S^*(\omega)\widehat n_2e^{i\omega t_2} + \beta_2\widehat S(\omega)\widehat n_1^*e^{-i\omega t_1}}{\beta_1^2|\widehat S(\omega)|^2 + \beta_1(\widehat S^*(\omega)\widehat n_1(\omega)e^{i\omega t_1} + \widehat S(\omega)\widehat n_1^*(\omega)e^{-i\omega t_1}) + \alpha}e^{-i\omega(t_2-t_1)}
\end{equation}
As can be seen immediately, this is more complicated than \cref{eq:cts_w_fourier_simple}. However, we will attempt to compare the two by considering the error $|\widehat w - \frac{\beta_2}{\beta_1}e^{-i\omega(t_2-t_1)}|$ between them. We shall bound this error above as follows,
\begin{align}
    \left|\widehat w - \frac{\beta_2}{\beta_1}e^{-i\omega(t_2-t_1)}\right| &= \left|\frac{\beta_1\beta_2 |\widehat S(\omega)|^2 + \beta_1\widehat S^*(\omega)\widehat n_2(\omega)e^{i\omega t_2} + \beta_2\widehat S(\omega)\widehat n_1^*(\omega)e^{-i\omega t_1}}{\beta_1^2|\widehat S(\omega)|^2 + \beta_1(\widehat S^*(\omega)\widehat n_1(\omega)e^{i\omega t_1} + \widehat S(\omega)\widehat n_1^*(\omega)e^{-i\omega t_1}) + \alpha} - \frac{\beta_2}{\beta_1}\right|\\
    &= \left|\frac{\beta_1\widehat S^*(\omega)\widehat n_2(\omega)e^{i\omega t_2} - \beta_2\widehat S^*(\omega)\widehat n_1(\omega)e^{i\omega t_1} - \frac{\beta_2}{\beta_1}\alpha}{\beta_1^2|\widehat S(\omega)|^2 + \beta_1(\widehat S^*(\omega)\widehat n_1(\omega)e^{i\omega t_1} + \widehat S(\omega)\widehat n_1^*(\omega)e^{-i\omega t_1}) + \alpha}\right|\\
    &\leq \frac{|\widehat S(\omega)|(\beta_1|\widehat n_2(\omega)| + \beta_2|\widehat n_1(\omega)|) + \frac{\beta_2}{\beta_1}\alpha}{|\beta_1^2|\widehat S(\omega)|^2 + \beta_1(\widehat S^*(\omega)\widehat n_1(\omega)e^{i\omega t_1} + \widehat S(\omega)\widehat n_1^*(\omega)e^{-i\omega t_1}) + \alpha|}\\
     &\leq \frac{|\widehat S(\omega)|(\beta_1|\widehat n_2(\omega)| + \beta_2|\widehat n_1(\omega)|) + \frac{\beta_2}{\beta_1}\alpha}{\beta_1^2|\widehat S(\omega)|^2 - 2\beta_1|\widehat S(\omega)||\widehat n_1(\omega)| - \alpha}.
\end{align}
Then for any error $\varepsilon_F<0$, and all $\omega$ we have
\begin{align}
     &\left|\widehat w - \frac{\beta_2}{\beta_1}e^{-i\omega(t_2-t_1)}\right| \leq \varepsilon_F\\
     \leftrightarrow & \frac{|\widehat S(\omega)|(\beta_1|\widehat n_2(\omega)| + \beta_2|\widehat n_1(\omega)|) + \frac{\beta_2}{\beta_1}\alpha}{\beta_1^2|\widehat S(\omega)|^2 - 2\beta_1|\widehat S(\omega)||\widehat n_1(\omega)| - \alpha}\leq\varepsilon_F\\
     \leftrightarrow & \alpha\left(\frac{\beta_2}{\beta_1}+\varepsilon_F\right) \leq |\widehat S(\omega)|(\beta_1^2\varepsilon_F |\widehat S(\omega)| - 2\beta_1\varepsilon_F|\widehat n_1(\omega)|-\beta_1|\widehat n_2(\omega)| - \beta_2|\widehat n_1(\omega)|).
\end{align}
Let $\sigma = \inf_\omega|\widehat S(\omega)|$ and $n_{\max} = \max\{\sup_\omega|\widehat n_1(\omega)|,\sup_\omega|\widehat n_2(\omega)|\}$.
Then we can conclude
\begin{equation}\label{eq:alpha_bound}
    \alpha \leq \frac{\beta_1^2\varepsilon_F\sigma-(\beta_1(1+2\varepsilon_F)+\beta_2)n_{\max}}{\frac{\beta_2}{\beta_1}+\varepsilon_F}\sigma.
\end{equation}
Note that $\sigma \gg n_{\max}$ since we assumed a high SNR, so the right hand side is positive. Thus for $\alpha$ sufficiently small, we get $\norm{\widehat w}_2 \approx \beta_2/\beta_1$ (up to error at most $\varepsilon_F$) and
\begin{equation}\label{eq:regularised_cts_w}
    w(t) \approx  \begin{cases}
        \frac{\beta_2}{\beta_1}& \textrm{if } t = t_2-t_1\\
        0& \textrm{otherwise}
    \end{cases}.
\end{equation}
We now see that \cref{eq:probability_delta_approx} is justified by \cref{eq:regularised_cts_w}. Note that while \cref{eq:alpha_bound} may provide some insight into the choice of regularization parameter $\alpha$, in practice, choosing $\alpha$ according to \cref{eq:alpha_bound} might not be optimal. There have been a variety of methods proposed for finding the optimal regularization parameter, cf. \cite{ridge_regression,doi:10.1137/S1064827599354147,doi:10.1137/1.9780898718836}. In particular NCP analysis may be well suited for this problem. Alternatively, one may optimize $\alpha$ by taking the environment in which the sound is recorded as context. For example, since the locations of the microphone detectors are known, one could produce and record sound signals coming from a variety of known locations in the environment. Then choose an appropriate regularization parameter $\alpha$ such that the error in the TDOA is minimized for all samples.

\section{Conclusion}
In this paper we described a procedure for determining the TDOA, $\Delta\tau$, between two received sound signals, recorded from the same source. The TDOA is the key value which allows us to localize the sound source. Our method presents a quantum advantage in comparison to state of the art classical beamforming techniques. We do this by encoding all possible time-shifts of one signal as a circulant matrix, and comparing them all in quantum parallel to the second signal. To ensure the robustness of our technique we employ a regularization in the our optimization problem \cref{eq:regression_problem_regularised}, which allows the comparison between the two signals to be effective in the presence of noise. This matching-and-regularizing technique can be computed efficiently on a quantum computer by block-encoding the circulant matrix and transforming the singular values of it via a QSVT circuit. The block-encoding can be done efficiently due to the circulant structure of the matrix. Overall (see \cref{thm:main}) with a circuit that has time complexity of order $\bigO(\log(1 / \varepsilon_P)/\log(\sqrt{\alpha+1}+\sqrt{\alpha})),$ we achieve an approximation error of at most $\varepsilon_{w} \leq \varepsilon_{QSVT}(1+\varepsilon_y) + \varepsilon_y,$ where 
\[
    \varepsilon_{QSVT}\leq\bigO(\varepsilon_P + \sqrt{\varepsilon_X}\log(1 / \varepsilon_P)/\log(\sqrt{\alpha+1}+\sqrt{\alpha})),
\]
(see \cref{eq:QSVT_approx_error}, and \cref{sec:qsvt_approx_error}). Recall that $N$ is the number of samples per signal, $\varepsilon_P$ is the polynomial approximation error in \cref{thm:poly_approx}, and $\varepsilon_X$ and $\varepsilon_y$ are the errors due to the state-preparation of the signals $x$ and $y$. The method is summarised as \cref{alg:main} in \cref{sec:qsvt}. Our classically simulated results support the claims we are making on this promising quantum algorithm. Furthermore, we provide an upper bound on the regularization parameter $\alpha$, as well as consider how to make an optimal choice depending on the problem parameters. For future directions, a key potential improvement would be to allow for the detection of the location of multiple sound sources, simultaneously. 

\ack{The authors declare no conflicts of interest.}

\data{The data that support the findings of this study are available upon reasonable request from the authors.}

\newpage

\appendix
\numberwithin{equation}{section}
\makeatletter
\renewcommand\@seccntformat[1]{Appendix~\csname the#1\endcsname.\quad}
\makeatother
\section{Polynomial Approximation}\label{apx:poly_approx}
\begingroup
\def\thetheorem{\ref{thm:poly_approx}}
\begin{theorem} 
    Suppose $\alpha>1/4$, then the function ${f(x)=\frac{x}{x^2+\alpha}}$ admits a poylnomial approximation $P(x)=\sum_{j=0}^d a_j T_j(x)$ 
        such that for all $x\in [-1,1]$ and $\varepsilon_P\in(0,1-\frac{1}{2\sqrt{\alpha}})$ we have,
    \begin{equation}
        |P(x)|\leq 1\quad\textrm{ and }\quad|f(x)-P(x)|_{[-1,1]}\leq \varepsilon_P,
    \end{equation}
    with 
    \begin{equation}
        a_{2j+1}=(-1)^j\frac{2(\sqrt{\alpha+1}-\sqrt{\alpha})^{2j+1}}{\sqrt{\alpha+1}},\quad a_{2j}=0
    \end{equation} and
    \begin{equation}
         d=\bigO\left(\frac{\log\left(\frac{1}{\varepsilon_P}\right)}{\log(\sqrt{\alpha+1}+\sqrt{\alpha})}\right).
    \end{equation}
\end{theorem}
\addtocounter{theorem}{-1}
\endgroup
\begin{proof}
    We begin by considering the partial fraction form of $f$, given by
    \begin{equation}
        f(x) = \frac{1}{2}\left(\frac{1}{x+i\sqrt{\alpha}}+\frac{1}{x-i\sqrt{\alpha}}\right).
    \end{equation}
    Let $y = e^{i\arccos x}$, then $2x = y+y^{-1}$, so
    \begin{equation}
        f(x) = \frac{2y}{y(y+2i\sqrt{\alpha})+1}+\frac{2y}{y(y-2i\sqrt{\alpha})+1}.
    \end{equation}
    Consider the polynomials $q_\pm(x):= y(y\pm 2i\sqrt{\alpha})+1$. The roots of $q_\pm$ are
    \begin{equation}
        z_1^\pm := \mp i(\sqrt{\alpha}+\sqrt{\alpha+1}) \textrm{ and } z_2^\pm:=\mp i(\sqrt{\alpha}-\sqrt{\alpha+1}).
    \end{equation}
    Note that the roots of $q_+$ and $q_-$ only differ by a sign. Then for some $A^+,A^-,B^+,B^-\in\R$, we can write
    \begin{equation}\label{eq:partial_fraction}
        \frac{2y}{y(y\pm2i\sqrt{\alpha})+1} = \frac{A^\pm}{y-z_1^\pm} + \frac{B^\pm}{y-z_2^\pm},
    \end{equation}
    It is quick to verify that
    \begin{equation}
        A^\pm = \frac{2z_1^\pm}{z_1^\pm-z_2^\pm} = \sqrt{\frac{\alpha}{\alpha+1}}+1,\textrm{ and }B^\pm = \frac{2z_2^\pm}{z_2^\pm-z_1^\pm}=1-\sqrt{\frac{\alpha}{\alpha+1}}.
    \end{equation}
    It follows that $A^+ = A^-$ and $B^+ = B^-$, hence we shall omit the superscripts from now on. Note that $|z_1^\pm| =\sqrt{\alpha+1}+\sqrt{\alpha} > 1$ and $|z_2^\pm| = \sqrt{\alpha+1}-\sqrt{\alpha}\in(0,1)$ for all $\alpha>0$. Now the first term of \cref{eq:partial_fraction} can be written as a geometric series, since $|z_1^\pm|^{-1}<1$ and $|y|=1$
    \begin{equation}
        \frac{A}{y-z_1^\pm} = -\frac{A}{z_1^\pm}\sum_{j=0}^\infty\left(\frac{y}{z_1^\pm}\right)^j.
    \end{equation}
    Similarly, for the second term
    \begin{equation}
        \frac{B}{y-z_2^\pm} = \frac{B}{y}\sum_{j=0}^\infty\left(\frac{z_2^\pm}{y}\right)^j.
    \end{equation}
    We can therefore write a Laurent series expansion for each term in $f(x)$, by defining the series coefficients
    \begin{equation}
        c_j^\pm := \begin{cases}
            \frac{-A}{(z_1^\pm)^{j+1}},&j\geq0\\
            \frac{B}{(z_2^\pm)^{j-1}},&j<0
        \end{cases}\quad\textrm{and } b_j = c^+_j+c^-_j.
    \end{equation}
    Then since the Laurent series of each term is absolutely convergent, we get a series for $f(x)$,
    \begin{equation}
        f(x) = \sum_{j=-\infty}^\infty b_j y^j.
    \end{equation}
    Now since $T_j(x) = \frac{1}{2}(y^j+y^{-j})$, we find that the Chebyshev coefficients for $f$ are given by
    \begin{equation}
        a_j = \frac{1}{2}(b_j + b_{-j}) = \frac{1}{2}\left(\frac{-A}{(z_1^+)^{j+1}}+\frac{B}{(z_2^+)^{1-j}}+\frac{-A}{(z_1^-)^{j+1}}+\frac{B}{(z_2^-)^{1-j}}\right).
    \end{equation}
    Since the roots $z^\pm_j$ differ only by the sign indicated in their superscript, for even Chebyshev coefficients we get
    \begin{equation}
        a_{2m} = \frac{1}{2}\left(\frac{-A}{(z_1^+)^{2m+1}}+\frac{B}{(z_2^+)^{1-2m}}+\frac{-A}{(-z_1^+)^{2m+1}}+\frac{B}{(-z_2^+)^{1-2m}}\right)= 0.
    \end{equation}
    This is as expected, since $f$ is an odd function. For the odd Chebyshev coefficients we get
    \begin{align}
        a_{2m+1} &= \frac{1}{2}\left(\frac{-A}{(z_1^+)^{2m+2}}+\frac{B}{(z_2^+)^{-2m}}+\frac{-A}{(-z_1^+)^{2m+2}}+\frac{B}{(-z_2^+)^{-2m}}\right)\\
        &= \frac{-A}{(z_1^+)^{2m+2}}+\frac{B}{(z_2^+)^{-2m}}\\
        &= \frac{(-1)^m}{\sqrt{\alpha+1}}\left((\sqrt{\alpha+1}+\sqrt{\alpha})^{-2m-1} + (\sqrt{\alpha+1}-\sqrt{\alpha})^{2m+1}\right).
    \end{align}
    We note that $(\sqrt{\alpha+1}+\sqrt{\alpha})^{-1} =\sqrt{\alpha+1}-\sqrt{\alpha}$. So we can simplify $a_{2m}$ to get the final form
    \begin{equation}
        a_{2m+1} = \frac{2(-1)^m(\sqrt{\alpha+1}-\sqrt{\alpha})^{2m+1}}{\sqrt{\alpha+1}}.
    \end{equation}

    We shall now analyze the degree $d$ required to achieve an approximation error of at most $\varepsilon_P$. We suppose that $d$ is odd, so there is some $D\in\mathbb{Z}$ such that $d=2D+1$. Consider
    \begin{align}
        |f(x)-P(x)| &= \left|\sum_{j=d+1}^\infty a_{j} T_{j}(x)\right|\\
        &\leq \sum_{j=d+1}^\infty |a_{j}|\\
        &=  \sum_{\substack{j=D+1}}^\infty \frac{2(\sqrt{\alpha+1}-\sqrt{\alpha})^{2j+1}}{\sqrt{\alpha+1}}.
    \end{align}
    Let $\beta = \sqrt{\alpha+1}-\sqrt{\alpha}$. Then $\beta\in(0,1)$, so $\sum_{j=0}^\infty (\beta^2)^{j} = (1-\beta^2)^{-1}$. Thus we can continue our analysis,
    \begin{equation}
        |f(x)-P(x)| = \frac{2\beta^{2D+3}}{\sqrt{\alpha+1}}\sum_{j=0}^\infty (\beta^2)^{j} = \frac{2\beta^{2D+3}}{(1-\beta^2)\sqrt{\alpha+1}}.\label{eq:poly_approx_bound}
    \end{equation}
    Therefore, if we want to have $|f(x)-P(x)|\leq\varepsilon_P$ for all $x\in[-1,1]$, we must have
    \begin{equation}
        \frac{2\beta^{2D+3}}{(1-\beta^2)\sqrt{\alpha+1}} \leq \varepsilon_P.
    \end{equation}
    After some algebra and taking the logarithm of both sides we have,
    \begin{equation}
        (2D+3)\log(\beta) \leq \log\left(\frac{(1-\beta^2)\sqrt{\alpha+1}}{2}\varepsilon_P\right).
    \end{equation}
    Then since $\beta<1$ we have $\log(\beta)<0$ so
    \begin{equation}
        D\geq \frac{1}{2\log(\beta)}\log\left(\frac{(1-\beta^2)\sqrt{\alpha+1}}{2}\varepsilon_P\right)-\frac{3}{2} =  \frac{1}{2\log(\frac{1}{\beta})}\log\left(\frac{1}{\varepsilon_P}\frac{2}{(1-\beta^2)\sqrt{\alpha+1}}\right)-\frac{3}{2}.
    \end{equation}
    Thus we can write
    \begin{equation}\label{eq:lower_bound_degree_of_poly_approx}
        D \geq \frac{\log\left(\frac{1}{\varepsilon_P}\right)+\log\left(\frac{2}{(1-\beta^2)\sqrt{\alpha+1}}\right)}{2\log(\frac{1}{\beta})}-\frac{3}{2}.
    \end{equation}
    Let us now consider the function $\zeta(\alpha) = (1-\beta^2)\sqrt{\alpha+1}$. This function is monotonically increasing, hence the term $\hat\zeta(\alpha):=\log\left(\frac{2}{\zeta(\alpha)}\right)$ is monotonically decreasing. Since we restrict $\alpha>1/4$, we know that
    \begin{equation}
        \hat\zeta(\alpha) < \hat\zeta(1/4) = 1+\log\left(1+\frac{1}{\sqrt{5}}\right)\approx 1.533.
    \end{equation}
    Thus $\hat\zeta(\alpha)$ is negligible in comparison to $\log(1/\varepsilon_P)$. Since $d = 2D+1$, we can therefore conclude that to get an approximation error of at most $\varepsilon_P$, we require a degree of order
    \begin{equation}
        d = \bigO\left(\frac{\log\left(\frac{1}{\varepsilon_P}\right)}{\log(\sqrt{\alpha+1}+\sqrt{\alpha})}\right).
    \end{equation}
    
\end{proof}

\begingroup
\def\thecorollary{\ref{cor:scaled_poly_approx}}
\begin{corollary}
   Suppose that $\alpha\in(0,1/4]$ and let $g:\R\to\R$ be the function given by
    \begin{equation}
        g(x) = 2\sqrt{\alpha}(1-\varepsilon_P)f(x) = \frac{2x(1-\varepsilon_P)\sqrt{\alpha}}{x^2+\alpha}.
    \end{equation}
    Then $g(x)$ admits an approximation $\tilde P(x)=2(1-\varepsilon_P)\sqrt{\alpha}\sum_{j=0}^d a_j T_j(x)$ such that for all $x\in [-1,1]$ we have $|\tilde P(x)|\leq 1$,
    \begin{equation}
        |g(x)-\tilde P(x)|_{[-1,1]}\leq \varepsilon_P,
    \end{equation}
    with $a_j$ as in \cref{thm:poly_approx} and 
    \begin{equation}
        d=\bigO\left(\frac{\log\left(\frac{1}{\varepsilon_P}\right)}{\log(\sqrt{\alpha+1}+\sqrt{\alpha})}\right).
    \end{equation}
\end{corollary}
\addtocounter{corollary}{-1}
\endgroup
\begin{proof}
The proof of this corollary follows from the proof above quite easily, as follows. Set $\kappa = 2(1-\varepsilon_p)\sqrt{\alpha}$ as the scaling factor. Recall \cref{eq:poly_approx_bound}, we replace $f$ and $P$ with their rescaled analogues, $g$ and $\tilde P$ respectively, to get
\begin{equation}
    |g(x)-P(x)|\leq\kappa\frac{2\beta^{2D+3}}{(1-\beta^2)\sqrt{\alpha+1}}.
\end{equation}
Then since $1-\beta^2 = 2\beta\sqrt{\alpha}$, it follows that
\begin{equation}
    |g(x)-P(x)|\leq\frac{2(1-\varepsilon_P)\beta^{2D+2}}{\sqrt{\alpha+1}}.
\end{equation}
Bounding the equation above by $\varepsilon_P$ and rearranging for $D$ we get
\begin{equation}
    D \geq \frac{\log\left(\frac{2(1-\varepsilon_P)}{\varepsilon_P\sqrt{\alpha+1}}\right)}{2\log(\sqrt{\alpha+1}+\sqrt{\alpha})} - 1.
\end{equation}
Since $d = 2D+1$, the result follows. 
\end{proof}
\section{Block-Encoding Error}\label{sec:block-encoding-error}
In this section we complete the proof of \cref{thm:block_encoding} (repeated below) which was given in \cref{sec:block_encoding}. Recall that the block-encoding error was the final step required to complete the proof.
\begingroup
\def\thetheorem{\ref{thm:block_encoding}}
\begin{theorem}
    The unitary $U_{X^\dagger}$ is a $(\norm{x}_1, m, 2\norm{x}_1\varepsilon_X)$-block-encoding of ${X^\dagger}$ (\cref{fig:block_encoding_circuit}). It can be implemented with $\bigO(n)$ one or two-qubit gates, and one call to each of $O_x$ and $\widetilde O_x$.
\end{theorem}
\addtocounter{theorem}{-1}
\endgroup
\begin{proof}[Proof of \cref{thm:block_encoding} (ctd)]
    Suppose that $O_x$ and $\widetilde O_x$ prepare the respective states with error at most $\varepsilon_X$, according to \cref{eq:state_prep_error,eq:state_prep_error_signed}. Let $V_x$ and $\widetilde V_x$ be unitaries such that
    \begin{equation}
        V_x \ket{0}^{\otimes m} = \frac{1}{\sqrt{\norm{x}_1}}\sum_{j=0}^{N-1} \sqrt{|x_{j}|}\ \ket{j},
    \end{equation}
    \begin{equation}
        \widetilde V_x \ket{0}^{\otimes m} = \frac{1}{\sqrt{\norm{x}_1}}\sum_{j=0}^{N-1} \textrm{sign}(x_j)\sqrt{|x_{j}|}\ \ket{j}.
    \end{equation}
    Also let $ \widetilde U_{X^\dagger}$ be a $(\norm{x}_1,m,0)$-block-encoding of $X^\dagger$ using $V_x$ and $\widetilde V_x$,
    \begin{equation}
        \widetilde U_{X^\dagger} = (V_x^\dagger\otimes\I)\Omega(\widetilde V_x\otimes\I).
    \end{equation}
    Recall that $\Omega = \prod_{j=0}^{n-1}\textrm{Control}_{(n-1)-j}(C^{2^{j}})$, as defined in \cref{sec:block_encoding}.
    Then we can begin to compute the block-encoding error of $U_{X^\dagger}$,
    \begin{align}
         \norm{X-\norm{x}_1\left(\langle0^m|\otimes \I\right)U_{X^\dagger}(|0^m\rangle\otimes \I)} &=\|X-\norm{x}_1\left(\langle0^m|\otimes \I\right)\widetilde U_{X^\dagger}(|0^m\rangle\otimes \I)\\ 
         &\qquad +\norm{x}_1\left(\langle0^m|\otimes \I\right)\widetilde U_{X^\dagger}(|0^m\rangle\otimes \I)\\
         &\qquad -\norm{x}_1\left(\langle0^m|\otimes \I\right)U_{X^\dagger}(|0^m\rangle\otimes \I)\|\\
         &\leq \norm{x}_1\norm{\left(\langle0^m|\otimes \I\right)(\widetilde U_{X^\dagger} - U_{X^\dagger})(|0^m\rangle\otimes \I)}
    \end{align}
    To simplify our notation, we let $\Theta = V_x - O_x$ and $\widetilde\Theta = \widetilde V_x - \widetilde O_x$. 
    Then we have $\norm{\Theta\ket{0^m}}_2\leq\varepsilon_X$, and similarly $\rnorm{\widetilde\Theta\ket{0^m}}_2\leq\varepsilon_X$. We shall use these facts below. Now, writing $\widetilde U_{X^\dagger} - U_{X^\dagger} $ in terms of $\Theta$ and $\widetilde\Theta$, we get
    \begin{align}
        \widetilde U_{X^\dagger} - U_{X^\dagger} &= (V_x^\dagger\otimes\I)\Omega(\widetilde V_x\otimes\I) - (V_x^\dagger\otimes\I)\Omega(\widetilde O_x\otimes\I) \\ &\qquad+ (V_x^\dagger\otimes\I)\Omega(\widetilde O_x\otimes\I) - (O_x^\dagger\otimes\I)\Omega(\widetilde O_x\otimes\I)\\
        &= (V_x^\dagger\otimes\I)\Omega(\widetilde \Theta\otimes\I) + (\Theta^\dagger\otimes\I)\Omega(\widetilde O_x\otimes\I).\label{eq:ux_wux_projected_diff}
    \end{align}
    When we project onto the top-left block of $\widetilde U_{X^\dagger}$ and $U_{X^\dagger}$ we get
    \begin{align}
        \left(\langle0^m|\otimes \I\right)(\widetilde U_{X^\dagger} - U_{X^\dagger})&(|0^m\rangle\otimes \I) =\\
        &=\left(\langle0^m|\otimes \I\right)((V_x^\dagger\otimes\I)\Omega(\widetilde \Theta\otimes\I)\nonumber\\
        &\qquad + (\Theta^\dagger\otimes\I)\Omega(\widetilde O_x\otimes\I))(|0^m\rangle\otimes \I)\\
        & = (\langle0^m|V_x^\dagger\otimes \I)\Omega(\widetilde \Theta|0^m\rangle\otimes \I) + (\bra{0^m}\Theta^\dagger\otimes\I)\Omega(\widetilde O_x|0^m\rangle\otimes \I). \label{eq:ux_wux_diff}
    \end{align}
    We consider the norm of each term,
    \begin{equation}\label{eq:ux_theta_bound}
        \rnorm{(\langle0^m|V_x^\dagger\otimes \I)\Omega(\widetilde \Theta|0^m\rangle\otimes \I)}\leq \rnorm{(\langle0^m|V_x^\dagger\otimes \I)} \rnorm{\Omega} \rnorm{(\widetilde \Theta|0^m\rangle\otimes \I)}\leq \rnorm{(\widetilde \Theta|0^m\rangle\otimes \I)} \leq \varepsilon_X.
    \end{equation}
    The second term is similarly bounded by $\varepsilon_X$ as well. Thus returning to \cref{eq:ux_wux_projected_diff}, using \cref{eq:ux_wux_diff,eq:ux_theta_bound}, as well as the triangle inequality we can conclude that 
    \begin{equation}
         \norm{X-\norm{x}_1\left(\langle0^m|\otimes \I\right)U_X(|0^m\rangle\otimes \I)} \leq 2\norm{x}_1\varepsilon_X.
    \end{equation}
    Hence $U_{X^\dagger}$ is a $(\norm{x}_1, m, 2\norm{x}_1\varepsilon_X)$-block-encoding of $X^\dagger$.
\end{proof}
\section{QSVT Approximation Error}\label{sec:qsvt_approx_error}
In this section we provide a proof of the approximation error for the QSVT, given in \cref{eq:QSVT_approx_error}.

Recall that \cref{eq:QSVT_approx_error} is
\[
     \norm{X^+ - (\bra{+}\otimes\widetilde\Pi) (U_{X^\dagger})^\Phi(\ket{+}\otimes\Pi)} \leq \varepsilon_P + 2\sqrt{\varepsilon_X}\left(\frac{4\log\left(\frac{1}{\varepsilon_P}\right)}{\log(\sqrt{\alpha+1}+\sqrt{\alpha})} + 9\right).
\]
\begin{proof}[Proof of \cref{eq:QSVT_approx_error}]
    Let $\widetilde U_{X^\dagger}$ be a $(1,m,0)$-block-encoding of $X^\dagger$, then $\widetilde\Pi\widetilde U_{X^\dagger}\Pi = X^\dagger$. Starting with the left hand side of \cref{eq:QSVT_approx_error}, by the triangle inequality we have,
    \begin{align}\label{eq:qsvt_approx_error_triangle_inequality}
         \norm{X^+ - (\bra{+}\otimes\widetilde\Pi) (U_{X^\dagger})^\Phi(\ket{+}\otimes\Pi)} 
         &\leq \norm{X^+ - (\bra{+}\otimes\widetilde\Pi) (\widetilde U_{X^\dagger})^\Phi(\ket{+}\otimes\Pi)}\\ &\quad +\norm{(\bra{+}\otimes\widetilde\Pi) ((\widetilde U_{X^\dagger})^\Phi - (U_{X^\dagger})^\Phi)(\ket{+}\otimes\Pi)}.
    \end{align}
    The first term on the right hand side can be bounded above using the bound from \cref{thm:poly_approx} on the error of the polynomial approximation $P$. Let $X = U\Sigma V^\dagger$ be the SVD of $X$. We begin by applying \cref{thm:qsvt_real}, followed by examining the SVD of each matrix.
    \begin{align}
        \norm{X^+ - (\bra{+}\otimes\widetilde\Pi) (\widetilde U_{X^\dagger})^\Phi(\ket{+}\otimes\Pi)} & = \norm{X^+-P^{(SV)}(X^\dagger)}\\
        &\leq\norm{V f(\Sigma)U^\dagger-V P(\Sigma)U^\dagger}\\
        &=\norm{V (f(\Sigma)- P(\Sigma))U^\dagger}\\
        & \leq \norm{f(\Sigma)- P(\Sigma)}.
    \end{align}
    Recall that $P(\Sigma)$ denotes the diagonal matrix whose elements are $P(\Sigma)_{ii} = P(\Sigma_{ii})$. The matrix $f(\Sigma)$ is defined analogously. Thus by \cref{thm:poly_approx} we have
    \begin{equation}
        \norm{f(\Sigma)- P(\Sigma)}\leq \max_{1\leq i\leq N}|(f-P)(\Sigma_{ii})|\leq\varepsilon_P.
    \end{equation}
    This provides an upper bound for the first term on the right hand side of \cref{eq:qsvt_approx_error_triangle_inequality}. We now consider the second term. We will apply \cref{thm:qsvt_real}, followed by lemma 22 of \cite{QSVT/10.1145/3313276.3316366} to get \cref{eq:svd_poly_diff_bound},
    \begin{align}
        \norm{(\bra{+}\otimes\widetilde\Pi) ((\widetilde U_{X^\dagger})^\Phi - (U_{X^\dagger})^\Phi)(\ket{+}\otimes\Pi)} 
        &= \norm{P^{(SV)}(X^\dagger) - P^{(SV)}(\widetilde\Pi U_{X^\dagger} \Pi)}\\
        &\leq 4d\sqrt{\norm{X^\dagger - \widetilde\Pi U_{X^\dagger} \Pi}}\label{eq:svd_poly_diff_bound}\\
        &\leq 4d\sqrt{2\varepsilon_X}.
    \end{align}
    Where $d$ is the degree of the polynomial approximation $P$. Thus we have an upper bound for the error of the QSVT that depends on $\varepsilon_P$ (the polynomial approximation error), $\varepsilon_X$ (the state-preparation error) and $d$.
    \begin{equation}
        \norm{X^+ - (\bra{+}\otimes\widetilde\Pi) (U_{X^\dagger})^\Phi(\ket{+}\otimes\Pi)}\leq \varepsilon_P + 4d\sqrt{2\varepsilon_X}.
    \end{equation}
    Since $d$ depends on our polynomial approximation, specifically on $\varepsilon_P$ and $\alpha$, we can replace the $d$ term with the appropriate expression. Recall \cref{eq:lower_bound_degree_of_poly_approx},
    \[
        D\geq\frac{\log\left(\frac{1}{\varepsilon_P}\right)+\log\left(\frac{1}{\sqrt{\alpha+1}}+\frac{1}{\sqrt{\alpha}}\right)}{2\log(\sqrt{\alpha+1}+\sqrt{\alpha})}-\frac{3}{2}.
    \]
    Note that the following function is monotonically decreasing for $\alpha >0$
    \begin{equation}
        h(\alpha):=\frac{\log\left(\frac{1}{\sqrt{\alpha+1}}+\frac{1}{\sqrt{\alpha}}\right)}{2\log(\sqrt{\alpha+1}+\sqrt{\alpha})}.
    \end{equation}
    Thus for the domain $(1/4,\infty)$, we know that
    \begin{equation}
        h(\alpha)<h(1/4) < \frac{\log\left(\dfrac{4\varphi}{\sqrt{5}}\right)}{2\log\varphi}\approx 1.01428 < \frac{9}{8},
    \end{equation}
    where $\varphi$ is the golden ratio. Thus we can set $D$ to be the smallest non-negative integer satisfying
    \begin{equation}
        D \geq \frac{\log\left(\frac{1}{\varepsilon_P}\right)}{2\log(\sqrt{\alpha+1}+\sqrt{\alpha})}-\frac{3}{8}.
    \end{equation}
    Then
    \begin{equation}
                D < \frac{\log\left(\frac{1}{\varepsilon_P}\right)}{2\log(\sqrt{\alpha+1}+\sqrt{\alpha})}+\frac{5}{8}.
    \end{equation}
    We can conclude by substituting $d = 2D+1$ into our error bound,
    \begin{equation}
        \norm{X^+ - (\bra{+}\otimes\widetilde\Pi) (U_{X^\dagger})^\Phi(\ket{+}\otimes\Pi)} \leq \varepsilon_P + 2\sqrt{\varepsilon_X}\left(\frac{4\log\left(\frac{1}{\varepsilon_P}\right)}{\log(\sqrt{\alpha+1}+\sqrt{\alpha})} + 9\right).
    \end{equation}
\end{proof}

\end{document}